\documentclass[11pt]{article}
\usepackage{amssymb}
\usepackage{amsmath}
\usepackage{amsthm}
\usepackage{fullpage}

\usepackage{libertine}
\usepackage{libertinust1math}

\usepackage{geometry}
\newtheorem{theorem}{Theorem}[section]
\newtheorem{lemma}[theorem]{Lemma}

\newtheorem{corollary}[theorem]{Corollary}
\newtheorem{claim}{Claim}[theorem]
\theoremstyle{definition}
\newtheorem{definition}{Definition} 

\newtheorem*{remark*}{\textbf{Remark}}
\newtheorem{remark}[theorem]{Remark}

\usepackage[normalem]{ulem}
\usepackage{braket}
\usepackage{url}
\usepackage{algorithm}
\usepackage{algpseudocode}
\usepackage{mathtools}
\usepackage[title]{appendix}
\usepackage[all]{xy}
\usepackage{physics}
\usepackage{cancel}
\usepackage{mdframed}
\usepackage[most]{tcolorbox}
\usepackage{enumitem}
\usepackage{comment}
\usepackage{array}
\usepackage{stackengine,scalerel}
\usepackage[dvipsnames]{xcolor}
\usepackage{booktabs}
\usepackage{tabularx}

\newcommand{\protlabel}[1]{\textbf{#1}}

\definecolor{DarkBlue}{RGB}{0,0,150}
\definecolor{NotSoDarkBlue}{RGB}{15,15,210}
\definecolor{DarkRed}{RGB}{150,0,0}
\definecolor{DarkGreen}{RGB}{0,100,0}
\usepackage[pdfstartview=FitH,pdfpagemode=UseNone,colorlinks,linkcolor=DarkRed,filecolor=blue,citecolor=DarkRed,urlcolor=DarkRed,pagebackref,breaklinks]{hyperref}
\usepackage{cleveref}

\usepackage{multirow} 

\newtheorem*{conjecture*}{\textbf{Conjecture}}

\newcommand{\negl}{\mathsf{negl}}

\newcommand{\Gen}{\mathsf{Gen}}
\newcommand{\Setup}{\mathsf{Setup}}
\newcommand{\Sign}{\mathsf{Sign}}

\newcommand{\Ver}{\mathsf{Ver}}

\newcommand{\Eval}{\mathsf{Eval}}
\newcommand{\pk}{\mathsf{pk}}
\newcommand{\sk}{\mathsf{sk}}
\newcommand{\eps}{\varepsilon}
\newcommand{\poly}{\mathsf{poly}}

\newcommand{\secp}{\lambda}
\newcommand{\QPT}{\mathsf{QPT}}

\newcommand{\PPT}{\mathsf{PPT}}
\newcommand{\OSS}{\mathsf{OSS}}
\newcommand{\CRS}{\mathsf{CRS}}

\newcommand{\IO}{\mathsf{iO}}
\newcommand{\Hash}{\mathsf{Hash}}
\newcommand{\Punc}{\mathsf{Punc}}
\newcommand{\Perm}{\mathsf{Permute}}
\newcommand{\kin}{k_\mathsf{in}}
\newcommand{\kout}{k_\mathsf{out}}
\newcommand{\klin}{k_\mathsf{lin}}

\newcommand{\calA}{\mathcal A}
\newcommand{\calB}{\mathcal B}
\newcommand{\calC}{\mathcal C}
\newcommand{\calD}{\mathcal D}

\newcommand{\calF}{\mathcal F}

\newcommand{\calH}{\mathcal H}

\newcommand{\calM}{\mathcal M}

\newcommand{\calP}{\mathcal P}

\newcommand{\calS}{\mathcal S}

\newcommand{\calU}{\mathcal U}
\newcommand{\calV}{\mathcal V}

\newcommand{\calX}{\mathcal X}
\newcommand{\calY}{\mathcal Y}

\newcommand{\sfF}{\mathsf F}

\newcommand{\sfO}{\mathsf O}
\newcommand{\sfP}{\mathsf P}

\newcommand{\bbZ}{\mathbb Z}

\newcommand{\bbE}{\mathbb E}

\newcommand{\bbN}{\mathbb N}
\newcommand{\bbF}{\mathbb F}

\def\matA{\mathbf{A}}
\def\matB{\mathbf{B}}
\def\matC{\mathbf{C}}

\def\vecb{\mathbf{b}}

\def\vecd{\mathbf{d}}
\def\vece{\mathbf{e}}

\def\vecu{\mathbf{u}}
\def\vecv{\mathbf{v}}
\def\vecw{\mathbf{w}}
\def\vecx{\mathbf{x}}
\def\vecy{\mathbf{y}}
\def\vecz{\mathbf{z}}

\DeclareMathOperator{\spn}{span}
\DeclareMathOperator{\ColSpan}{ColSpan}

\newcommand{\probcond}[2]{\Pr \left[
\begin{array}{l}#1\end{array} \; : \;
\begin{array}{l}#2\end{array} \right]
}

\makeatletter
\newcommand{\customlabel}[2]{%
   \protected@write \@auxout {}{\string \newlabel {#1}{{#2}{\thepage}{#2}{#1}{}} }%
   \hypertarget{#1}{#2}
}
\makeatother

\title{A Note on One-Shot Signatures}
\author{Andrew Huang\thanks{\texttt{E-mail: a\_huang@berkeley.edu}}\\UC Berkeley}

\begin{document}
\maketitle
\begin{abstract}
One-shot signatures (OSS) are a powerful and uniquely quantum cryptographic primitive which allows anyone, given common reference string, to come up with a public verification key $\mathsf{pk}$ and a secret signing state $\ket{\mathsf{sk}}$. With the secret signing state, one can produce the signature of {\em any one} message, but no more. In a recent breakthrough work, Shmueli and Zhandry (CRYPTO 2025) constructed one-shot signatures assuming post-quantum indistinguishability obfuscation and the hardness of Learning with Errors (LWE).

In this note, we show that it suffices to assume the existence of post-quantum indistinguishability obfuscation and collision-resistant hash functions.
\end{abstract}

\newpage
\enlargethispage{1cm}
\tableofcontents
\pagenumbering{roman}
\newpage
\pagenumbering{arabic}

\section{Introduction}\label{sec:intro}
One-shot signatures (OSS), first defined in the work of Amos, Georgiou, Kiayias and Zhandry~\cite{AGKZ20}, are a uniquely quantum form of digital signatures~\cite{GMR88} where, given some public parameters, anyone can sample a classical verification key together with a quantum signing key. The signing key allows anyone to produce a classical signature of any single message of their choice. In particular, the signing key self-destructs once a signature is produced. Security requires that given the public parameter, no quantum polynomial-time algorithm can produce valid signatures for two different messages. One-shot signatures are very powerful: they immediately imply a number of quantum cryptographic primitives, including quantum money, quantum lightning, non-interactive and publicly verifiable proofs of quantumness and certified min-entropy, and more \cite{Zha21b, DS22}.

In a recent breakthrough work, Shmueli and Zhandry~\cite{SZ25} gave the first construction of one-shot signatures. In the plain model, they show a construction assuming post-quantum secure indistinguishability obfuscation (pqIO), one-way functions (pqOWF), lossy functions (pqLF), and (essentially) a noisy trapdoor claw-free function (pqNTCF), the latter three of which can be instantiated assuming the post-quantum subexponential learning with errors (LWE) assumption. The follow-up work of Huang, Shmueli, Vaikuntanathan, and Zhandry~\cite{HSVZ26} constructed one-shot signatures under similar assumptions with perfect correctness and improved efficiencies (i.e. shorter signing keys and signatures).

In this note we show that the construction of \cite{SZ25} is secure assuming only generic cryptographic primitives, thereby answering a question of Shmueli and Zhandry \cite{SZ25}.
\begin{theorem}[Informal]
  There exist one-shot signature schemes in the plain model assuming the existence of post-quantum subexponentially-secure indistinguishability obfuscation (pqIO) and post-quantum subexponentially-secure collision-resistant hash functions (pqCRHFs).
\end{theorem}

We observe that due to recent work of Anthropic~\cite{Ant26} combined with constructions of CRHFs from LPN \cite{BLVW19,YZW+19}, we obtain the first construction of one-shot signatures from the post-quantum subexponential hardness of LPN. 
\begin{corollary}
    Assuming the Learning Parities with Noise (LPN) problem with noise rate $1/\sqrt{n}$ is hard for $2^{\Omega(\sqrt{n}/\log n)}$-time quantum adversaries, there exists a one-shot signature scheme.
\end{corollary}

We also note that assuming the work of \cite{CCM26} is correct and extends to the post-quantum setting, we can also obtain a construction of one-shot signatures from the subexponential hardness of LWE (although this is already implied by the work of \cite{SZ25}).

\subsection{Concurrent and Independent Work}
The recent work of Bacho, Cojocaru, Nishimaki, and Yamakawa~\cite{BCNY26} considers a similar question, although their construction of one-shot signatures relies on a worst-case assumption on sampling claws and focuses on the question of short signing keys following \cite{HSVZ26}. We suspect that it should be relatively straightforward to adapt the proofs here to the setting of \cite{HSVZ26} as well and obtain asymptotically optimal keys under suitably strong (but generic) cryptographic assumptions, but we leave such exploration to future work.

\subsection{AI Disclosure}
The proof idea underlying this paper was found by ChatGPT 6 Astra. The author subsequently verified, simplified, and developed the argument presented here, and takes full responsibility for its correctness and exposition.

\section{Preliminaries}\label{sec:prelims}
\paragraph{Notations.}
We will let $\PPT$ denote classical probabilistic polynomial-time algorithms, and $\QPT$ quantum polynomial-time algorithms. 

For a matrix $\matA \in \bbZ_2^{n \times m}$, let $\matA^{[i:j]}$ denote the $i$th through $j$th columns of $\matA$, and let $\matA^{[k]}$ refer to the $k$th column of $\matA$. For a matrix $\matA$ as above, we will let $\ColSpan(\matA)$ denote the subspace generated by the columns of $\matA$. Throughout this work, we will slightly abuse notation and refer to spans (denoted by $\spn\{\cdot\}$) of sets of vectors as well as sets of vectors and subspaces. For example, $\spn\{\ColSpan(\matA), \vece_1\}$ refers to the set of all vectors which can be written as the linear combination of the unit vector $\vece_1$ and the column vectors of $\matA$.

\begin{definition}[One-Shot Signatures, adapted from \cite{AGKZ20,SZ25,HSVZ26}]\label{def:OSS}
    A one-shot signature (OSS) scheme is a tuple of algorithms $(\Setup, \Gen, \Sign, \Ver)$ together with message-space $(\calM_{\secp})_{\secp \in \mathbb{N}}$ with the following interface:
    \begin{itemize}
        \item $\CRS \gets \Setup(1^{\secp})$: A $\PPT$ algorithm that, given the security parameter $\secp$, samples a classical common reference string $\CRS$.
        \item $(\pk, \ket*{\sk}) \gets \Gen(\CRS)$: A $\QPT$ algorithm that takes the classical $\CRS$ and samples a classical public key $\pk$ and a quantum secret key $\ket*{\sk}$.
        \item $\sigma \gets \Sign(\CRS, \ket*{\sk}\!, m)$: A $\QPT$ algorithm that, given $\CRS$, the quantum key $\ket*{\sk}$ and any message $m \in \calM_{\secp}$, produces a classical signature $\sigma$.
        \item $\Ver(\CRS, \pk, m, \sigma) \in \{0, 1\}$: A classical deterministic polynomial-time algorithm which verifies a message $m$ and signature $\sigma$ relative to a public key $\pk$ and a common reference string $\CRS$.
        \end{itemize}
        The algorithms satisfy the following correctness and security properties:

        \begin{itemize}
        \item \textbf{Correctness:} There exists a negligible function $\negl(\secp)$ such that for any $\secp \in \bbN$ and $m \in \calM_{\secp}$,
           \[ \probcond{
            \Ver(\CRS, \pk, m, \sigma_m) = 1
            }{\CRS \gets \Setup(1^{\secp}) \\ (\pk, \ket{\sk}) \gets \Gen(\CRS) \\ \sigma_m \gets \Sign(\CRS, \ket*{\sk}, m)} \geq 1-\negl(\secp). 
            \]
        \item \textbf{Strong Security:} For any $\QPT$ algorithm $\calA$ there exists a negligible function $\negl(\secp)$ such that
            \[ \probcond{(m_0, \sigma_0) \neq (m_1, \sigma_1) \hspace{5pt} \land \\
            \Ver(\CRS, \pk, m_0, \sigma_0) = 1 \hspace{5pt} \land \\ 
            \Ver(\CRS, \pk, m_1, \sigma_1) = 1 } {\CRS \gets \Setup(1^{\secp}) \\ (\pk, m_0, m_1, \sigma_0, \sigma_1) \gets \calA(\CRS)}
            \leq \negl(\secp).
            \] 
    \end{itemize}
\end{definition}

\begin{definition}[Puncturable PRFs]\label{def:pprf}
    A puncturable pseudorandom function (P-PRF) is a triple of efficient algorithms $(\sfF, \Punc, \Eval)$ with an associated output-length function $m(\secp)$ with the following interface:
    \begin{itemize}
        \item $\sfF : \{0, 1\}^{\secp} \times \{0, 1\}^{*} \to \{0, 1\}^{m(\secp)}$ is a deterministic polynomial-time algorithm.
        \item $\Punc(k, S)$ is a $\PPT$ algorithm which takes as input a key $k \in \{0, 1\}^{\secp}$ and a set of points $S \subseteq \{0, 1\}^{*}$. It outputs a punctured key $k\{S\}$.
        \item $\Eval(k\{S\}, x)$ is a deterministic polynomial-time algorithm.
    \end{itemize}
    The algorithms satisfy the following correctness and security properties:
    \begin{itemize}
        \item \textbf{Correctness:} For any $\secp \in \bbN$, $S \subseteq \{0,1\}^{*}$, $k \in \{0,1\}^{\secp}$, $x \notin S$, and $k\{S\}$ in the support of $\Punc(k, S)$, we have that $$\Eval(k\{S\}, x) = \sfF(k, x)~.$$
        \item \textbf{(Post-Quantum) Security:} A puncturable PRF is $(f,\epsilon)$-secure for some functions $f: \bbN \to \bbN$ and $\epsilon:\bbN \to [0,1]$ if for every $f(\secp)$-time quantum algorithm $\calA$, the following experiment with $\calA$ outputs $1$ with probability at most $\frac{1}{2}+\eps(\secp)$:
        \begin{itemize}
            \item $\calA(1^{\secp})$ produces a set $S \subseteq \{0, 1\}^{*}$.
            \item The experiment chooses a random $k \gets \{0, 1\}^{\secp}$ and computes $k\{S\} \gets \Punc(k, S)$. For each $x \in S$, it also sets $y_x^0 := \sfF(k, x)$ and samples $y_x^1 \gets \{0, 1\}^{m(\secp)}$ uniformly at random. Then, it chooses a random bit $b$. It finally gives $k\{S\}$ and $\{(x, y_x^b)\}_{x \in S}$ to $\calA$.
            \item $\calA$ outputs a guess $b'$ for $b$. The experiment outputs $1$ if and only if $b' = b$.
        \end{itemize}
    \end{itemize}
    Concretely, a sub-exponentially secure P-PRF scheme would be one for which there exists a positive real constant $c > 0$ such that the scheme is $(2^{\secp^c}, \frac{1}{2^{\secp^c}})$-secure.
\end{definition}

\begin{definition}[Indistinguishability Obfuscation (iO)]
    An indistinguishability obfuscator for Boolean circuits is a probabilistic polynomial-time algorithm $\IO(\cdot, \cdot, \cdot)$ with the following properties:
    \begin{itemize}
        \item \textbf{(Perfect) Correctness:} For all $\secp, s \in \bbN$, Boolean circuits $C$ of size at most $s$, and all inputs $x$, 
            \[ \Pr[\sfO_C(x) = C(x): \sfO_C \gets \IO(1^{\secp}, 1^s, C)] = 1. \]
        \item \textbf{(Post-Quantum) Security:} An iO scheme is $(f,\epsilon)$-secure for some functions $f: \bbN \to \bbN$ and $\epsilon:\bbN \to [0,1]$ if for every $f(\secp)$-time quantum algorithm $\calA$, and every two classical circuits $C_0, C_1$ with the same functionality and size at most $s$,
            \[ \probcond{\calA(1^\secp, \sfO_b)=b}{b \gets \{0,1\} \\ \sfO_{b} \gets \IO(1^{\secp}, 1^s, C_b)} \leq  \frac{1}{2} + \epsilon(\secp)  \]
    \end{itemize}
    Concretely, a sub-exponentially secure iO scheme would be one for which there exists a positive real constant $c > 0$ such that the scheme is $(2^{\secp^c}, \frac{1}{2^{\secp^c}})$-secure. When the upper bound on the size of the circuits is clear from the context, we will omit the size parameter $1^s$ from the input to the obfuscator. 
\end{definition}

\noindent
We will use the following lemma from \cite{CLTV15, SZ25}:
\begin{lemma}[\cite{CLTV15, SZ25}]\label{lemma:obfuscating_samplers}
    Let $\calX$ be a finite set and let $\calD_0$ and $\calD_1$ be two distribution samplers that take as input an index $x$ and some random coins $r$, and output a sample.
    Suppose that given the samplers $\mathcal{D}_0$ and $\mathcal{D}_1$, for every $x \in \calX$, the distributions $\calD_0(x; \cdot)$ and $\calD_1(x; \cdot)$ are $(f_D, \delta_D)$-indistinguishable. Let $P$ be a program that makes queries to an oracle $O: \calX \to \calY$.
    
    Let $(\sfF, \Punc, \Eval)$ be a $(f_{\sfF}, \delta_{\sfF})$-secure puncturable PRF and let $\IO$ be a $(f_{\IO}, \delta_{\IO})$-secure iO scheme.
    Let 
        \[ E_{0,k_0}(x) := \calD_0(x; \sfF(k_0, x)) \hspace{.1in} \mbox{and} \hspace{.1in} E_{1,k_1}(x) := \calD_1(x; \sfF(k_1, x)), \]
    for uniformly random keys $k_0$ and $k_1$.
    
    Then for a sufficiently large polynomial $s$, $\IO(1^\secp, 1^s, P^{E_{0, k_0}})$ and $\IO(1^\secp, 1^s, P^{E_{1, k_1}})$ are $(f, \delta)$-indistinguishable, where 
        \[ f = \min(f_{\sfF}, f_{\IO}, f_D) \hspace{.1in} \mbox{and} \hspace{.1in} \epsilon = O(|\calX| \cdot (\delta_{\sfF} + \delta_{\IO} + \delta_D))~. \]
\end{lemma}

\begin{definition}[Permutable PRPs, \cite{SZ25}]
    Let $G = \{G_N\}_{N \in \bbN}$ be a collection where each $G_N$ is a set of permutations over $[N]$. An output-permutable PRP (OP-PRP) for $G$ is a tuple of algorithms $(\Pi, \Pi^{-1}, \Perm, \Eval, \Eval^{-1})$ with the following interface:
    \begin{itemize}
        \item \textbf{Efficient Permutations:} For any key $k \in \{0, 1\}^{\secp}$ and any desired ``block size'' $N$, $\Pi(k, \cdot)$ is an efficiently computable permutation on $[N]$ with $\Pi^{-1}(k, \cdot)$ being its efficiently computable inverse. The same is true of $\Eval$ and $\Eval^{-1}$. 
        \item \textbf{Output Permuting:} $\Perm(k, \Gamma, c)$ is a deterministic polynomial-time procedure which takes as input a key $k \in \{0, 1\}^{\secp}$, the circuit description of a permutation $\Gamma \in G_N$, and a bit $c$. It outputs a permuted key $k^{\Gamma, c}$.
        \end{itemize}
        The algorithms satisfy the following guarantees:
        \begin{itemize}
        \item \textbf{Output Permuted Correctness:} For all $\secp \in \bbN$, $k \in \{0, 1\}^{\secp}$, $c \in \{0,1\}$, $\Gamma \in G_N$, and $x, z \in [N]$,
        \begin{align*}
            \Eval(k^{\Gamma, c}, x) &= \begin{cases} \Pi(k, x) & \text{if $c = 0$} \\ \Gamma(\Pi(k, x)) & \text{if $c = 1$}\end{cases} \\
            \Eval^{-1}(k^{\Gamma, c}, z) &= \begin{cases} \Pi^{-1}(k, z) & \text{if $c = 0$} \\ \Pi^{-1}(k, \Gamma^{-1}(z)) & \text{if $c = 1$}\end{cases}.
        \end{align*}
        with probability $1$. We call $k^{\Gamma, c} \gets \Perm(k, \Gamma, c)$ a permuted key.
        \item \textbf{(Post-Quantum) Security:} 
        An OP-PRP family is $(f,\epsilon)$-secure for some functions $f: \bbN \to \bbN$ and $\epsilon:\bbN \to [0,1]$ if every $f(\secp)$-time quantum interactive algorithm $\calA$ outputs $1$ with probability at most $\frac{1}{2}+\eps(\secp)$ in the following experiment:
        \begin{itemize}
            \item $\calA(1^{\secp})$ produces a block size $N$ (in binary) and the description of a permutation $\Gamma \in G_N$.
            \item The experiment chooses a random $k \gets \{0, 1\}^{\secp}$ and a random bit $c \in \{0, 1\}$. It gives $k^{\Gamma, c} \gets \Perm(k, \Gamma, c)$ to $\calA$.
            \item $\calA$ produces a guess $c'$ for $c$. The experiment outputs $1$ if $c' = c$.
        \end{itemize}
    \end{itemize}
    Concretely, a sub-exponentially secure OP-PRP scheme would be one such that there exists a positive real constant $c > 0$ such that the scheme is $(2^{\secp^c}, \frac{1}{2^{\secp^c}})$-secure.
\end{definition}
\begin{remark}[From \cite{SZ25}]
    We will often overload notation, and use the same symbol for both $\Pi$ and $\Eval$ (and corresponding symbols for $\Pi^{-1}$ and $\Eval^{-1}$), when clear from context whether we are using a permuted or normal key. In this case, an OP-PRP would be just a triple $(\Pi, \Pi^{-1}, \Perm)$.
    
    We say that a PRP is an input permutable (IP-)PRP if we apply $\Gamma$ to the inputs rather than the outputs of $\Pi$ (and accordingly apply $\Gamma^{-1}$ to the output, and not the input, of $\Pi^{-1}$). A PRP which is simultaneously an IP-PRP and OP-PRP is called a permutable PRP (P-PRP).
\end{remark}

\begin{definition}[Decomposable Permutations, \cite{SZ25}]
    Let $N \in \bbN$, $\Gamma$ a permutation on $[N]$, and let $T, s : \bbN \to \bbN$. We say that $\Gamma$ is $(T(N), s(N))$-decomposable if there exists a sequence of permutations $\Gamma_0, \ldots, \Gamma_{T(N)}$ such that:
    \begin{enumerate}
        \item $\Gamma_0$ is the identity,
       and $\Gamma_{T(N)} = \Gamma$.
        \item Each $\Gamma_i, \Gamma_i^{-1}$ has circuit size at most $s(N)$.
        \item For each $i$, either (a) $\Gamma_i = \Gamma_{i-1}$ or (b) there exists a $z_i \in [N]$ such that $\Gamma_i = \Gamma_{i-1} \circ (z_i \enspace z_i+1)$. Here $(z_i \enspace z_i+1)$ is the neighbor-swap permutation for $z_i$, which swaps between $z_i$ and $z_i + 1 \pmod{N}$, and acts as the identity on all other elements in $[N]$.
    \end{enumerate}
    In the uniform setting, we will additionally ask that there is a uniform polynomial-time (quantum) algorithm which, given the description of $\Gamma$ and $i$, constructs both $z_i$ (if it exists) and the circuits for $\Gamma_i, \Gamma_i^{-1}$.
\end{definition}

We refer the reader to \cite{SZ25} for examples of decomposable permutations; we will only need to consider two such classes of efficiently decomposable permutations.
\begin{lemma}[\cite{SZ25}]\label{lemma:decomposable_perms}
The following classes of permutations are decomposable:
\begin{enumerate}
    \item Affine permutations $\vecx \to \matA \vecx + \vecb$, where $\matA \in \bbZ_2^{n \times n}$ is invertible and $\vecb \in \bbZ_2^n$, are $(O(2^n \times n^2), \poly(n))$-decomposable.
    \item If $N = N_0 \cdot N_1$, and for every $v \in [N_0]$, $\Gamma_v$ is a $(T, s)$-decomposable permutation on domain $[N_1]$, the controlled permutation $\Gamma$ with domain $[N] := [N_0] \times [N_1]$ where $\Gamma$ applies $\Gamma_v$ to $[N_1]$ conditioned on the element in $[N_0]$ being $v$ is $(T \cdot N_0, s+\poly\log(N))$-decomposable.
\end{enumerate}
\end{lemma}

\begin{theorem}[Theorem 39, \cite{SZ25}]\label{theorem:OP_PRPs}
    Let $T$ be any exponential function and $p$ any polynomial. Assuming the existence of sub-exponentially-secure one-way functions and sub-exponentially-secure iO, there exists an P-PRP for the class of $(T, p)$-decomposable permutations. Moreover, the P-PRP is itself $(T, p)$-decomposable.
\end{theorem}

We also use the following lemma from \cite{SZ25} which allows us to use OP-PRP's in conjunction with indistinguishability obfuscation:
\begin{lemma}[Lemma 40, \cite{SZ25}]\label{lemma:PRPs}
    Let $\Gamma$ be a permutation, let $(\Pi, \Pi^{-1}, \Perm)$ be an $(f_{\sfP}, \delta_{\sfP})$-secure OP-PRP for a class of permutations which includes $\Gamma$, and let $\IO$ be a $(f_{\IO}, \delta_{\IO})$-secure iO scheme. Then for a sufficiently large polynomial $s$,  
        \[ \IO(1^{\secp}, 1^s, P^{\Pi(k, \cdot), \Pi^{-1}(k, \cdot)}) \approx_{\min(f_{\sfP}, f_{\IO}), O(\delta_{\sfP}+\delta_{\IO})} \IO(1^{\secp}, 1^s, P^{\Gamma(\Pi(k, \cdot)), \Pi^{-1}(k, \Gamma^{-1}(\cdot))}), \]
    where $k \gets \{0,1\}^{\secp}$ is uniformly random.
\end{lemma}

We will use the following anti-concentration lemma in our security proof.
\begin{lemma}\label{lemma:anticoncentration}
    Let $m, w \in \bbN^{+}$ such that $m \geq 3w$, $m = \poly(\secp)$, and $w = \Theta(\secp)$. For any subspace $S \subseteq \bbZ_2^m$ let $C_{S}$ some canonical classical circuit that checks membership in $S$, say by Gaussian elimination. Let $\IO$ an indistinguishability obfuscation scheme that is $(f(\cdot), \frac{1}{f(\cdot)})$-secure, and assume that $(f(\cdot), \frac{1}{f(\cdot)})$-secure injective one-way functions exist for $f(w) := 2^{w^{\delta}}$ for some constant $\delta > 0$.

    Let $W \subseteq \bbZ_2^m$ be a uniformly random $2w$-dimensional subspace. Then, assuming $p$ is sufficiently large, for every quantum $\poly(\secp)$-time algorithm $\calA$ there exists a negligible function $\negl(\secp)$ such that
        \[ \Pr\left[\vecz \in W \setminus \{0^m\} : \vecz \gets \calA(O_{W^\perp}), O_{W^\perp} \gets \IO(1^{w}, 1^{p}, C_{W^\perp})\right] \leq \negl(\secp). \]
\end{lemma}
\begin{proof}
Fix a sufficiently large polynomial $q = q(\secp)$. Consider the following two hybrid experiments:
\begin{itemize}
    \item \textbf{Hybrid $\mathsf{Hyb}_0$.} Sample $q+1$ independent obfuscations $O_{W^\perp}^0, \ldots, O_{W^\perp}^q$ of $C_{W^\perp}$ with security parameter $w$ and size parameter $p$ before running $\calA$ on each. Replace every output outside $W$ with the zero vector, and let $\vecz_0, \ldots, \vecz_q$ denote the resulting vectors. The hybrid outputs $1$ if $\vecz_0 \notin \spn\{\vecz_1, \ldots, \vecz_q\}$.
    \item \textbf{Hybrid $\mathsf{Hyb}_1$.} Sample a uniformly random $w$-dimensional subspace $U \subseteq W$ (equivalently, we can sample $U$ first, and then sample $W$ uniformly among all $2w$-dimensional superspaces of $U$). Then sample $O_{W^\perp}^0 \gets \IO(1^{w}, 1^p, C_{W^{\perp}})$ and $O_{U^\perp}^1, \ldots, O_{U^\perp}^q \gets \IO(1^{w}, 1^p, C_{U^{\perp}})$ before proceeding as in $\mathsf{Hyb}_0$.
\end{itemize}
Since $U$ is a random subspace of $W$, then $U^{\perp}$ is a random superspace of $W^{\perp}$ and thus by \cite[Lemma 24]{SZ25}, 
    \[ \{O_{W^\perp}: O_{W^\perp} \gets \IO(1^w, 1^p, C_{W^\perp})\} \approx_{(f(w)-\poly(w), w/f(w))} \{O_{U^\perp}: O_{U^\perp} \gets \IO(1^w, 1^p, C_{U^\perp})\}. \]
By padding and a hybrid argument it is clear that
\begin{align*}
    \{ O_{W^\perp}^0, \ldots, O_{W^\perp}^q: O_{W^\perp}^i \gets \IO(1^w, 1^p, C_{W^\perp}) \} \approx_{(f(w) - q \cdot \poly(w), q \cdot w/f(w))} \\
    \{ O_{W^\perp}^0, O_{U^\perp}^1, \ldots, O_{U^\perp}^q: O_{W^\perp}^0 \gets \IO(1^w, 1^p, C_{W^\perp}), O_{U^\perp}^i \gets \IO(1^w, 1^p, C_{U^\perp}) \}.
\end{align*}
Since $\calA$ is $\QPT$ and $w = \Theta(\secp)$ we have that
    \[ \left|\Pr[\mathsf{Hyb}_0 = 1] - \Pr[\mathsf{Hyb}_1 = 1]\right| \leq O(q \cdot w/f(w))) = \frac{\poly(\secp)}{2^{\Omega(\secp^\delta)}} = \negl(\secp). \]

We now turn back to considering each of the hybrids. Observe that among any collection of vectors in $W$, at most $2w$ vectors can lie outside the span of all the other vectors, since such vectors must be linearly independent. Since $\vecz_0, \ldots, \vecz_q$ are distributed identically and independently for a fixed $W$,
    \[ \Pr[\mathsf{Hyb}_0 = 1] \leq \frac{2w}{q+1}. \]

We now move to analyzing hybrid $\mathsf{Hyb}_1$. We begin by fixing $U$. Conditioned on $U$, the raw outputs $\widehat{\vecz}_1,\ldots,\widehat{\vecz}_q$ of $\calA$ on obfuscations $O_{U^{\perp}}^1, \ldots, O_{U^{\perp}}^q$ are independent of $W$.

Fix $i \in [q]$ and additionally condition on a particular raw output $\widehat{\vecz}_i$. If $\widehat{\vecz}_i \in U$, then $\widehat{\vecz}_i \in W$ since $U \subseteq W$ and thus $\vecz_i = \widehat{\vecz}_i \in U$. On the other hand, if $\widehat{\vecz}_i \notin U$, then $\vecz_i \notin U$ only if $\widehat{\vecz}_i \in W$, since otherwise $\widehat{\vecz}_i$ will be replaced with the zero vector which belongs to $U$. By symmetry, we have that
    \[ \Pr[\widehat{\vecz}_i \in W \mid U, \widehat{\vecz}_i] = \frac{2^{2w}-2^w}{2^m-2^w} \leq 2^{-w}, \]
since $W$ is a uniformly random superspace of $U$ conditioned on $U$ and $\widehat{\vecz}_i$. Thus, averaging over $\widehat{\vecz}_i$ gives $\Pr[\vecz_i \notin U \mid U] \leq 2^{-w}$. We therefore conclude by a union bound that $\Pr[\spn\{\vecz_1, \ldots, \vecz_q\} \subseteq U] \geq 1 - q \cdot 2^{-w}$. Since such a bound holds for every fixed choice of $U$ it also holds without conditioning on $U$.

We now fix $W$ and the first filtered output $\vecz_0$. Recall that the first execution of $\calA$ receives an obfuscation of $C_{W^\perp}$, so conditioned on $W$, the output $\vecz_0$ is independent of $U$. If $\vecz_0 \neq 0^m$, then by construction $\vecz_0$ is a nonzero vector in $W$, so
    \[ \Pr[\vecz_0 \in U \mid W, \vecz_0] = \frac{2^w-1}{2^{2w}-1} \leq 2^{-w}. \]
By averaging over $W$ we see that $\Pr[\vecz_0 \neq 0^m \land \vecz_0 \in U] \leq 2^{-w}$.

Putting these bounds together we see that
\begin{align*}
    \Pr[\mathsf{Hyb}_1 = 1] &= \Pr[\vecz_0 \notin \spn\{\vecz_1, \ldots, \vecz_q\}] \\
    &\geq \Pr[\vecz_0 \notin U] - \Pr[\spn\{\vecz_1, \ldots, \vecz_q\} \not\subseteq U] \\
    &\geq \Pr[\vecz_0 \neq 0^m] - \Pr[\vecz_0 \neq 0^m \land \vecz_0 \in U] - \Pr[\spn\{\vecz_1, \ldots, \vecz_q\} \not\subseteq U] \\
    &\geq \Pr[\calA(O_{W^\perp}) \in W \setminus \{0^m\}]- 2^{-w} - q \cdot 2^{-w} \\
    &\geq \Pr[\calA(O_{W^\perp}) \in W \setminus \{0^m\}] - \negl(\secp).
\end{align*}
Combining this with the indistinguishability between the two hybrids we see that
    \[ \Pr[\calA(O_{W^\perp}) \in W \setminus \{0^m\}] \leq \Pr[\mathsf{Hyb}_1 = 1] + \negl(\secp) \leq \Pr[\mathsf{Hyb}_0 = 1] + \negl(\secp) = \frac{2w}{q+1}+\negl(\secp). \]
Since we can take $q$ to be an arbitrarily large polynomial we conclude that $\Pr[\calA(O_{W^\perp}) \in W \setminus \{0^m\}]$ must in fact be negligible.
\end{proof}

\section{Our Construction}\label{sec:construction}
The construction we analyze is (essentially) the one presented in \cite[Construction 54]{SZ25}; we review the details here for clarity.

Let $\secp \in \bbN$ be the statistical security parameter. We use the following parameters:
     \[ s := 16 \cdot \secp, r := s \cdot (\secp-1),
    \hspace{.1in} n := r+\frac{3}{2} \cdot s,
    \hspace{.1in} \mbox{and} \hspace{.1in} d := 2r. \]
Let $\kappa := \poly(\secp) \geq d$ be the cryptographic security parameter and $p := \poly(\kappa) = \poly(\secp)$ be the size parameter, for some sufficiently large polynomials. 

Let $\IO$ be an iO scheme, $(\sfF, \Punc, \Eval)$ a puncturable PRF, and $(\Pi, \Pi^{-1}, \Perm)$ a permutable PRP for the class of all $(2^{\poly(\kappa)}, \poly(\kappa))$-decomposable permutations.

\begin{figure}[!ht]
\centering
\begin{minipage}{0.98\linewidth}
\setlength{\parskip}{3pt}
\hrule
\vspace{0.5ex}
\begin{center}
\textbf{\underline{OSS Scheme}}
\end{center}

\protlabel{\colorbox{lightgray}{$\OSS.\Setup(1^{\secp})$:}}
Sample $\kin, \kout, \klin \gets \{0, 1\}^{\kappa}$. $\Pi(\kin, \cdot)$ is a permutation with domain $\{0, 1\}^n$, $\Pi(\kout, \cdot)$ is a permutation with domain $\{0, 1\}^d$, and $\sfF(\klin, \cdot)$ is a PRF with inputs in $\{0, 1\}^d$ that outputs some polynomial number of bits. Let $H(\cdot)$ denote the first $r$ output bits of $\Pi(\kin, \cdot)$ and $J(\cdot)$ denote the remaining $n-r$ bits. For each $\vecy \in \{0, 1\}^d$, let $\matA_\vecy \in \bbZ_2^{n \times (n-r)}$ be a with full column-rank, and $\vecb_\vecy \in \bbZ_2^n$ be a vector, both generated pseudorandomly by the output of $\sfF(\klin, \vecy)$.
        
As the common reference string output $\CRS = (\calP, \calP^{-1}, \calD)$ where $\calP \gets \IO(1^{\kappa}, 1^p, P)$, $\calP^{-1} \gets \IO(1^{\kappa}, 1^p, P^{-1})$, and $\calD \gets \IO(1^{\kappa}, 1^p, D)$ such that
\begin{itemize}
    \item $P(x) = (\vecy, \matA_\vecy \cdot J(x) + \vecb_\vecy)$ where $\vecy \gets \Pi^{-1}(\kout, H(x) \| 0^{d-r})$,
    \item $P^{-1}(\vecy, \vecu) = \begin{cases} \Pi^{-1}(\kin, \vecw || \vecz) & \exists \, \vecw, \vecz: (\Pi(\kout, \vecy) = \vecw \| 0^{d-r}) \land (\matA_\vecy \cdot \vecz + \vecb_\vecy = \vecu), \\ \bot & \text{otherwise,} \end{cases}$
    \item $D(\vecy, \vecv) = \begin{cases} 1 & \text{if } \vecv^{T} \cdot \matA_\vecy = 0^{n-r}, \\ 0 & \text{otherwise.} \end{cases}$
\end{itemize}

Let $\Hash(\CRS, x)$ refer to the first $d$ bits of $\calP(x)$. For simplicity we will always take the message space $\calM_{\secp}$ to be $\{0, 1\}$.

\medskip
\protlabel{\colorbox{lightgray}{$\OSS.\Gen(\CRS)$:}}
Prepare the state $\ket{+}^{\otimes n} = \sum_{x \in \{0, 1\}^n} \ket{x}$ and apply $\calP$. Measure $\Hash$ to get a string $\pk := \vecy$ and state $\sum_{x: \calP(x)_{[1:d]} = \vecy} \ket{x} \ket*{\matA_\vecy \cdot \vecw_{\vecx} + \vecb_\vecy}$, where $\vecw_{\vecx}$ is $J(\vecx)$ interpreted as a vector in $\bbZ_2^{n-r}$. Apply $\calP^{-1}(\vecy, \cdot)$ to uncompute $x$, resulting in the state $\ket{\sk} := (\vecy, \sum_{x: \calP(x)_{[1:d]} = \vecy} \ket*{\matA_\vecy \cdot \vecw_{\vecx} + \vecb_\vecy})$. Output $(\pk, \ket{\sk})$.

\medskip
\protlabel{\colorbox{lightgray}{$\OSS.\Sign(\CRS, \ket{\sk}\!, m)$:}} See \cite{SZ25}.

\medskip
\protlabel{\colorbox{lightgray}{$\OSS.\Ver(\CRS, \pk, m, \sigma)$:}}
Output 1 if $\sigma_{[1]} = m$ and $\calP^{-1}(\pk, \sigma) \neq \bot$; else, output 0.

\vspace{0.5ex}
\hrule
\end{minipage}
\caption{The OSS scheme of \cite{SZ25}.}
\label{fig:oss-scheme}
\end{figure}

\subsection{Correctness}
\begin{lemma}\label{lemma:signing_prefix}
There exists a negligible function $\negl(\secp)$ such that for any $\secp \in \bbN$ and $m \in \calM_{\secp}$,
    \[ \probcond{
    \Ver(\CRS, \pk, m, \sigma_m) = 1
    }{\CRS \gets \Setup(1^{\secp}) \\ (\pk, \ket{\sk}) \gets \Gen(\CRS) \\ \sigma_m \gets \Sign(\CRS, \ket*{\sk}, m)} \geq 1-\negl(\secp). 
    \]
\end{lemma}
Lemma \ref{lemma:signing_prefix} follows immediately from the correctness proof in \cite{SZ25}.

\subsection{Strong Security}
We now show that the one-shot signature scheme is strongly secure.

We begin by considering what happens when we ``bloat'' the dual oracle. Let $\widetilde{\Setup}(1^{\secp}, n, r, \ell)$ denote the following modified setup protocol. It samples a distribution over $\calP, \calP^{-1}, \calD$. $\calP$ and $\calP^{-1}$ are defined identically; however, our new dual program $\calD' := \IO(1^{\kappa}, 1^p, D')$ will be a relaxed version of the original dual program $\calD := \IO(1^{\kappa}, 1^p, D)$:
    \[ D'(\vecy, \vecv) = \begin{cases} 1 & \text{if } \vecv^T \cdot \matA_\vecy^{[\ell+1:n-r]} = 0^{n-r-\ell}, \\ 0 & \text{otherwise.} \end{cases} \]
Observe that $\widetilde{\Setup}(1^{\secp}, n, r, 0)$ is precisely the distribution of programs in Construction \ref{fig:oss-scheme}. Informally, the following lemma roughly states that any adversary $\calA$ that finds a collision given access to $\calP$, $\calP^{-1}$, and $\calD$, is also likely to find a collision given access to $\calP$, $\calP^{-1}$, and $\calD'$.
\begin{lemma}\label{lemma:bloating_dual}
    Suppose there is a $\QPT$ algorithm $\calA$ such that
        \[ \Pr[(y_0 = y_1) \land (x_0 \neq x_1):\begin{aligned} (\calP, \calP^{-1}, \calD) &\gets \Setup(1^{\secp}) \\ (x_0, x_1) &\gets \calA(\calP, \calP^{-1}, \calD) \\ (y_b, \vecu_b) &\gets \calP(x_b)\end{aligned}] \geq \eps, \]
    for some non-negligible function $\eps := \eps(\secp)$.
    
    Suppose that the primitives used in Construction \ref{fig:oss-scheme} are $(f(\kappa), \frac{1}{f(\kappa)})$-secure for $f(\kappa) := 2^{\kappa^{\delta}}$ for some constant $\delta > 0$.\footnote{Note that this implies the existence of $(f(\kappa), \frac{1}{f(\kappa)})$-secure injective one-way functions via \cite{BPW15} and an appropriate choice of $\delta$.} Then, for sufficiently large polynomials $\kappa$ and $p$,
        \[ \Pr[\begin{array}{l} (y_0 = y_1 := \vecy) \hspace{5pt} \land \\ (\vecu_0-\vecu_1) \notin \ColSpan\left(\matA_\vecy^{[2:n-r]}\right) \end{array}:\begin{aligned} (\calP, \calP^{-1}, \calD') & \gets \widetilde{\Setup}(1^{\secp}, n, r, 1) \\ (x_0, x_1) & \gets \calA(\calP, \calP^{-1}, \calD') \\ (y_b, \vecu_b) & \gets \calP(x_b)\end{aligned}] \geq \eps/2-\negl(\secp). \]
\end{lemma}
\begin{proof}[Proof of Lemma \ref{lemma:bloating_dual}]
    We will consider a series of hybrids, and show that the success probability in each pair of hybrids is computationally close. We define $t := n - r - 1$ and $w := \lfloor t/3 \rfloor = \Theta(\secp)$.
    \begin{itemize}
        \item \textbf{$\mathsf{Hyb}_0$: The original execution of $\calA$.}
        
        By definition, $\calA$ succeeds with probability $\eps_0 \geq \eps$.
        \item \textbf{$\mathsf{Hyb}_1$: Using obfuscated circuits inside $D$.}
        Sample $O_{\{0^{n-r}\}} \gets \IO(1^{w}, 1^p, C_{0^{n-r}})$ and replace the circuit $D$ with the circuit
            \[ D_1(\vecy, \vecv) = O_{\{0^{n-r}\}}\big(\vecv^T \cdot \matA_{\vecy}\big). \]
        Since the functionality of the dual program remains unchanged, by the security of the outer obfuscation, the success probability of $\calA$ in this hybrid is
            \[ \eps_1 \geq \eps_0 - \frac{1}{f(\kappa)} = \eps - \negl(\secp). \]
        \item \textbf{$\mathsf{Hyb}_2$: Relaxing dual verification.}
        Sample a uniformly random $2w$-dimensional subspace $W \subseteq \bbZ_2^{n-r}$ and replace $O_{\{0^{n-r}\}}$ with the obfuscated program $O_{W^{\perp}} \gets \IO(1^w, 1^p, C_{W^{\perp}})$ so that $D_1$ has now been replaced with the circuit
            \[ D_2(\vecy, \vecv) = O_{W^\perp}\big(\vecv^T \cdot \matA_{\vecy}\big). \]
        By the subspace-hiding guarantee of \cite[Lemma 24]{SZ25}, the success probability of $\calA$ in this hybrid is
            \[ \eps_2 \geq \eps_1-\frac{n-r-2w}{f(w)} \geq \eps - \negl(\secp). \]
        \item \textbf{$\mathsf{Hyb}_3$: Changing the success predicate.} 
        Recall that in $\mathsf{Hyb}_2$, we say that $\calA$ is successful if it produces a pair $x_0 \neq x_1$ such that $y_0 = y_1 := \vecy$ (in which case $J(x_0) - J(x_1) \neq 0^{n-r}$). We now say that $\calA$ is successful only if $y_0 = y_1 = \vecy$ \emph{and} $J(x_0) - J(x_1) \notin W$.
        
        Consider the algorithm $\calB$ that, given $O_{W^\perp}$, generates the primal, inverse, and dual programs as in $\mathsf{Hyb}_2$, runs $\calA$, and outputs $z$. By Lemma \ref{lemma:anticoncentration}, $\Pr[z \in W \setminus \{0^{n-r}\}] \leq \negl(\secp)$, so the success probability of $\calA$ in this hybrid is
            \[ \eps_3 \geq \eps_2 - \negl(\secp) \geq \eps - \negl(\secp). \]
        \item \textbf{$\mathsf{Hyb}_4$: Changing the success predicate \emph{again}.}
        After sampling $W$, sample a uniformly random $t$-dimensional subspace $V$ satisfying $W \subseteq V \subseteq \bbF_2^{n-r}$. We now say that $\calA$ is successful only if $y_0 = y_1 = \vecy$ \emph{and} $J(x_0) - J(x_1) \notin V$.

        Condition on $W$ and all the randomness used in generating the programs and executing $\calA$. In particular, this fixes $J(x_0) - J(x_1)$. If $y_0 = y_1 = \vecy$ and $J(x_0) - J(x_1) \notin W$, then
            \[ \Pr[J(x_0) - J(x_1) \in V \mid W, J(x_0) - J(x_1)] = \frac{2^t-2^{2w}}{2^{n-r}-2^{2w}} \leq 1/2. \]
        It follows that the success probability of $\calA$ in this hybrid is
            \[ \eps_4 \geq \eps_3/2 \geq \eps/2-\negl(\secp). \] 
        \item \textbf{$\mathsf{Hyb}_5$: Bloat the dual program.}
        Replace $O_{W^\perp}$ with $O_{V^\perp} \gets \IO(1^w, 1^{p}, C_{V^\perp})$. Thus, $D_2$ is now replaced with the circuit
            \[ D_3(\vecy, \vecv) = O_{V^\perp}\left(\vecv^T \cdot \matA_{\vecy}\right). \]

        Observe that the joint distribution of $(W, V)$ can equivalently be sampled by first choosing a uniformly random $t$-dimensional subspace $V$, and then choosing a uniformly random $2w$-dimensional subspace $W \subseteq V$. If we fix $V$, then $W^\perp$ is a uniformly random $(n-r-2w)$-dimensional superspace of the one-dimensional subspace $V^\perp$.

        By the subspace-hiding guarantee of \cite[Lemma 24]{SZ25}, the success probability of $\calA$ in this hybrid is
            \[ \eps_5 \geq \eps_4 - \frac{n-r-2w-1}{f(w)} \geq \eps/2-\negl(\secp). \]
        \item \textbf{$\mathsf{Hyb}_6$: Removing the inner obfuscation.}
        Let $V_0 := \{0\} \times \bbZ_2^t$. Given $V$, efficiently compute an invertible linear transformation $R: \bbZ_2^{n-r} \to \bbZ_2^{n-r}$ such that $R^2 = I_{n-r}$ and $R(V) = V_0$.
        
        Define the function $J'(x) := R(J(x))$ and for each $\vecy \in \bbZ_2^d$ define the matrix $\matB_{\vecy} := \matA_{\vecy} \cdot R$. We modify the primal and inverse programs to use $\matB_{\vecy}$ in place of $\matA_{\vecy}$, and $P$ uses $J'(x)$ instead of $J(x)$ while $P^{-1}$ applies $R$ before applying $\Pi^{-1}(\kin, \cdot)$. We simultaneously replace the dual program with
            \[ D_4(\vecy, \vecv) = \begin{cases} 1 & \text{if } \vecv^T \cdot \matB_{\vecy}^{[2:n-r]} = 0^{n-r-1}, \\ 0 & \text{otherwise.} \end{cases}. \]
        Finally, the success condition becomes $y_0 = y_1 = \vecy$ and $R(J(x_0)-J(x_1)) = R(J(x_0))-R(J(x_1)) \notin V_0$.

        The primal programs are functionally equivalent because
            \[ \matB_{\vecy} J'(x) + \vecb_{\vecy} = \matA_{\vecy} \cdot R \cdot R(J(x)) + \vecb_{\vecy} = \matA_{\vecy} \cdot J(x) + \vecb_{\vecy}. \]
        Similarly, the inverse programs are functionally equivalent.

        For the dual programs, observe that
            \[ \vecv^T \cdot \matA_{\vecy} \in V^\perp \Longleftrightarrow \vecv^T \cdot \matA_{\vecy} \cdot R \in V_0^\perp \Longleftrightarrow \vecv^T \cdot \matB_{\vecy} \in V_0^\perp, \]
        and $V_0^{\perp} = \spn\{10^{n-r-1}\}$, so $D_3$ and $D_4$ are functionally equivalent as well.
        
        Finally, our success conditions are equivalent since by construction, $J(x_0) - J(x_1) \notin V$ if and only if $R(J(x_0)-J(x_1)) \notin V_0$. Thus, by the security of the outer obfuscations of the three programs, the success probability of $\calA$ in this hybrid is
            \[ \eps_6 \geq \eps_5 - O\left(\frac{1}{f(\kappa)}\right) = \eps/2 - \negl(\secp). \]
        \item \textbf{$\mathsf{Hyb}_7$: Using the security of the P-PRP.}
        Sample all components except $\kin$ for the initial permutation, thus defining the subspace $V$ and transformation $R$.
        
        Now consider the permutation $\Gamma(h_0, h_1) := h_0 \| R(h_1)$. For every value $h_0 \in \{0, 1\}^r$, multiplying by $R$ is an affine transformation, which is $(2^{n-r} \cdot (n-r)^2, \poly(n-r))$-decomposable by Lemma \ref{lemma:decomposable_perms}. Thus, $\Gamma$ applies a controlled decomposable permutation and is itself a $(2^r \cdot 2^{n-r} \cdot (n-r)^2, \poly(n-r) + \poly\log(2^n)) = (2^n \cdot n^2, \poly(n)) = (2^{\poly(\kappa)}, \poly(\kappa))$-decomposable permutation by Lemma \ref{lemma:decomposable_perms}. 

        Thus, if we switch to applying $\Gamma$ to the output of $\Pi$ (and $\Gamma^{-1}$ to the input of $\Pi^{-1}$), since the circuits $P$ and $P^{-1}$ which use $\Pi$ and $\Pi^{-1}$ are obfuscated, this change is $(f(\kappa), O(1/f(\kappa)))$-computationally indistinguishable by Lemma \ref{lemma:PRPs}.
        
        We now consider switching back to $\Pi$ and $\Pi^{-1}$ instead of $\Gamma \circ \Pi$ and $\Pi^{-1} \circ \Gamma^{-1}$ and simultaneously switching back to $J(\cdot)$ instead of $J'(\cdot)$. Since these two switches involve applying $R$ twice in a row, $P$ and $P^{-1}$ remain functionally equivalent. Thus, by the security of the outer obfuscation scheme, this change is $(f(\kappa), O(1/f(\kappa)))$-computationally indistinguishable. Thus, the success probability of $\calA$ in this hybrid is
            \[ \eps_7 \geq \eps_6 - O\left(\frac{1}{f(\kappa)}\right) \geq \eps/2-\negl(\secp). \]
        \item \textbf{$\mathsf{Hyb}_8$: Using the security of outside iO.}
        
        Recall the process in $\mathsf{Hyb}_7$ for generating the matrices $\matB_{\vecy}$ in all three circuits $P$, $P^{-1}$, and $D$: given $\vecy$ we apply a puncturable PRF with key $\klin$ to obtain $(\matA_\vecy, \vecb_\vecy)$. We then compute $\matB_{\vecy} := \matA_{\vecy} \cdot R$ and use $(\matB_\vecy, \vecb_\vecy)$ in all circuits. Our goal is to apply Lemma \ref{lemma:obfuscating_samplers}, so we will describe two distributions and a puncturable PRF.

        The first distribution $\calD_0$ takes as input $\vecy$ and randomness $r$, uses $r$ to generate $(\matA_\vecy, \vecb_\vecy)$, computes $\matB_\vecy := \matA_\vecy \cdot R$, and outputs $(\matB_\vecy, \vecb_\vecy)$. The second distribution $\calD_1$ takes as input $\vecy$ and randomness $r$ and uses $r$ to generate $(\matA_\vecy, \vecb_\vecy)$. Since $R$ is an invertible matrix, it is easy to see that multiplying a random full-rank matrix $\matA_{\vecy}$ by $R$ produces another random full-rank matrix and thus $\calD_0$ and $\calD_1$ are statistically equivalent. 

        We now define the circuits $E_0(\vecy) = \calD_0(\vecy; \sfF(\klin, \vecy))$ and $E_1(\vecy) = \calD_1(\vecy; \sfF(\klin', \vecy))$ for freshly sampled keys $\klin, \klin'$. Observing that all three circuits now call $E_0$ as a black box, we see that Lemma \ref{lemma:obfuscating_samplers} implies that switching to calling $E_1$ in all three circuits is $(f(\kappa), O(2^d/f(\kappa)))$-computationally indistinguishable. 
        
        Therefore, we have that the success probability of $\calA$ in $\mathsf{Hyb}_8$ is
            \[ \eps_8 \geq \eps_7 - O\left(\frac{2^d}{f(\kappa)}\right) \geq \eps/2-\negl(\secp). \]
    \end{itemize}
    We conclude by noting that $\mathsf{Hyb}_8$ is exactly the distribution $(\calP, \calP^{-1}, \calD') \gets \widetilde{\Setup}(1^{\secp}, n, r, 1)$ and corresponding success predicate. 
\end{proof}

We now show that given an adversary which succeeds with a bloated dual program, one can actually entirely simulate the dual with only access to the primal program obfuscations.
\begin{lemma}\label{lemma:simulating_dual}
    Suppose there is a $\QPT$ algorithm $\calA$ such that
        \[ \Pr[\begin{array}{l} (y_0 = y_1 := \vecy) \hspace{5pt} \land \\ (\vecu_0-\vecu_1) \notin \ColSpan\left( \matA_\vecy^{[2:n-r]}\right) \end{array}:\begin{aligned} (\calP, \calP^{-1}, \calD') &\gets \widetilde{\Setup}(1^{\secp}, n, r, 1) \\ (x_0, x_1) &\gets \calA(\calP, \calP^{-1}, \calD') \\ (y_b, \vecu_b) &\gets \calP(x_b)\end{aligned}] \geq \eps, \]
    for some non-negligible function $\eps := \eps(\secp)$.
    
    Suppose that the primitives used in Construction \ref{fig:oss-scheme} are $(f(\kappa), \frac{1}{f(\kappa)})$-secure for $f(\kappa) := 2^{\kappa^{\delta}}$ for some constant $\delta > 0$. Then for sufficiently large polynomials $\kappa$ and $p$ there is a $\QPT$ algorithm $\calB$ such that
        \[ \Pr[(\overline{y}_0 = \overline{y}_1) \land (\overline{x}_0 \neq \overline{x}_1):\begin{aligned} (\overline{\calP}, \overline{\calP}^{-1}, \overline{\calD}) &\gets \widetilde{\Setup}(1^{\secp}, r+1, r, 0) \\ (\overline{x}_0, \overline{x}_1) &\gets \calB(\overline{\calP}, \overline{\calP}^{-1}) \\ (\overline{y}_b, \overline{\vecu}_b) &\gets \overline{\calP}(\overline{x}_b)\end{aligned}] \geq \eps-\negl(\secp). \]
\end{lemma}
\begin{proof}
    The proof of this lemma follows directly from the proof of \cite[Lemma 57]{SZ25}.
\end{proof}

Having reduced to the dual-free case, we now show that we can simulate access to both the primal and the inverse programs given access to only the hash function $\Hash$.

Specifically we define $\widehat{\Setup}(1^{\secp})$ as follows:
\begin{itemize}
    \item Sample $\kin, \kout \gets \{0, 1\}^{\kappa}$, which define the permutations $\Pi(\kin, \cdot)$ with domain $\{0, 1\}^{r+1}$ and $\Pi(\kout, \cdot)$ with domain $\{0, 1\}^d$. Let $H(\cdot)$ denote the first $r$ output bits of $\Pi(\kin, \cdot)$ and $J(\cdot)$ denote the remaining bit. Output $\CRS = \calF$ where $\calF \gets \IO(1^{\kappa}, 1^p, F)$ and $F(x) = \Pi^{-1}(\kout, H(x) \| 0^{d-r})$.
\end{itemize}

\begin{lemma}\label{lemma:simulating_inverse}
    Suppose there is a $\QPT$ algorithm $\calA$ such that
        \[ \Pr[(\overline{y}_0 = \overline{y}_1) \land (\overline{x}_0 \neq \overline{x}_1):\begin{aligned} (\overline{\calP}, \overline{\calP}^{-1}, \overline{\calD}) &\gets \widetilde{\Setup}(1^{\secp}, r+1, r, 0) \\ (\overline{x}_0, \overline{x}_1) &\gets \calA(\overline{\calP}, \overline{\calP}^{-1}) \\ (\overline{y}_b, \overline{\vecu}_b) &\gets \overline{\calP}(\overline{x}_b)\end{aligned}] \geq \eps, \]
    for some non-negligible function $\eps := \eps(\secp)$.
    
    Suppose that the primitives used in Construction \ref{fig:oss-scheme} are $(f(\kappa), \frac{1}{f(\kappa)})$-secure for $f(\kappa) := 2^{\kappa^{\delta}}$ for some constant $\delta > 0$. Then for sufficiently large polynomials $\kappa$ and $p$, there is a $\QPT$ algorithm $\calB$ such that
        \[ \Pr[(\widehat{y}_0 = \widehat{y}_1) \land (\widehat{x}_0 \neq \widehat{x}_1):\begin{aligned} \calF &\gets \widehat{\Setup}(1^{\secp}) \\ (\widehat{x}_0, \widehat{x}_1) &\gets \calB(\calF) \\ \widehat{y}_b &\gets \calF(\widehat{x}_b)\end{aligned}] \geq \eps-\negl(\secp). \]
\end{lemma}
\begin{proof}
    Given $\calF \gets \widehat{\Setup}(1^{\secp})$ and the code of $\calA$, $\calB$ acts as follows:
    \begin{itemize}
        \item Sample a puncturable PRF key $k_{\sfF}$ that outputs a sufficient (polynomial in $\kappa$) number of bits. On input $\vecy \in \{0, 1\}^d$, use the pseudorandomness of $\sfF(k_{\sfF}, \vecy)$ to generate a vector $\vecd_\vecy \in \bbZ_2^{r+1}$ and full-rank matrix $\matC_{\vecy} \in \bbZ_2^{(r+1) \times (r+1)}$; we write as shorthand $(\matC_{\vecy}, \vecd_\vecy) \gets \sfF(k_{\sfF}, \vecy)$ to refer to this process. This defines the following circuits:
        \item $(\vecy \in \bbZ_2^d, \vecu \in \bbZ_2^{r+1}) \gets \widehat{P}(x \in \bbZ_2^{r+1})$: 
        \begin{itemize}
            \item $\vecy \in \bbZ_2^d \gets \calF(x)$.
            \item $(\matC_\vecy \in \bbZ_2^{(r+1) \times (r+1)}, \vecd_\vecy \in \bbZ_2^{r+1}) \gets \sfF(k_{\sfF}, \vecy)$.
            \item $\vecu \gets \matC_\vecy \cdot x + \vecd_\vecy$.
        \end{itemize}
        \item $(x \in \bbZ_2^{r+1} \cup \{\bot\}) \gets \widehat{P}^{-1}(\vecy \in \bbZ_2^d, \vecu \in \bbZ_2^{r+1})$:
        \begin{itemize}
            \item $(\matC_\vecy, \vecd_\vecy) \gets \sfF(k_{\sfF}, \vecy)$.
            \item $x \gets \matC_\vecy^{-1} \cdot (\vecu-\vecd_\vecy)$.
            \item Output $x$ if $\calF(x) = \vecy$, else output $\bot$.
        \end{itemize}
        \item Generate obfuscations $\widehat{\calP} \gets \IO(1^{\kappa}, 1^p, \widehat{P})$ and $\widehat{\calP}^{-1} \gets \IO(1^{\kappa}, 1^p, \widehat{P}^{-1})$.
    \end{itemize}
    Finally, $\calB$ runs $(\widehat{x}_0, \widehat{x}_1) \gets \calA(\widehat{\calP}, \widehat{\calP}^{-1})$ and outputs $(\widehat{x}_0, \widehat{x}_1)$. 

    Observe that $\calB$ is $\QPT$ assuming $\calA$ is $\QPT$, and since the first component of $\widehat{P}(x)$ is precisely $\calF(x)$, any collision found by $\calA$ will also be a collision in $\calF$. It therefore remains to show that $(\widehat{\calP}, \widehat{\calP}^{-1})$ is computationally indistinguishable from $(\overline{\calP},\overline{\calP}^{-1}) \gets \widetilde{\Setup}(1^\secp, r+1, r, 0)$.

    We do this by considering the following sequence of hybrids:
    \begin{itemize}
        \item \textbf{$\mathsf{Hyb}_0$: The original execution of $\calB$.}
        We denote the success probability of $\calB$ in this hybrid by $\eps_{\calB}$.
        \item \textbf{$\mathsf{Hyb}_1$: Removing the inner obfuscation.}
        Remove the obfuscation of $\calF$ and use the underlying plain circuit $F$. By the correctness of the inner $\IO$ scheme, we have not changed the functionality of the outer circuits $\widehat{P}$ and $\widehat{P}^{-1}$, so the security of the outer $\IO$ scheme guarantees that this change is $(f(\kappa), O(1/f(\kappa)))$-computationally indistinguishable.
        \item \textbf{$\mathsf{Hyb}_2$: Using the security of outside iO.}
        Recall that for every vector $\vecy \in \Im(F)$ we can write $\Pi(\kout, \vecy) = \vecw \| 0^{d-r}$, and so the preimage set $F^{-1}(\vecy)$ is given by $x_0 = \Pi^{-1}(\kin, \vecw \| 0)$ and $x_1 = \Pi^{-1}(\kin, \vecw \| 1)$. We may therefore describe $F^{-1}(\vecy)$ as a coset of a one-dimensional subspace. Specifically, we can write
            \[ F^{-1}(\vecy) = \left\{ \widehat{\matA}_\vecy \cdot z + \widehat{\vecb}_\vecy: z \in \bbZ_2\right\}, \]
        where $\widehat{\matA}_\vecy := x_0 + x_1$ is nonzero and $\widehat{\vecb}_\vecy := x_0$. In particular, for every $x$ satisfying $F(x) = \vecy$, we have the following identity:
            \[ x = \widehat{\matA}_{\vecy} \cdot J(x)+ \widehat{\vecb}_{\vecy}, \]
        where $J(x)$ is the last output bit of $\Pi(\kin, x)$. For every $\vecy \notin \Im(F)$, we instead set $\widehat{\matA}_{\vecy} := 10^r$ and $\widehat{\vecb}_{\vecy} := 0^{r+1}$.
        
        Observe that
        \begin{align*}
            \matC_\vecy \cdot x + \vecd_\vecy = \matC_\vecy\left(\widehat{\matA}_\vecy \cdot J(x) + \widehat{\vecb}_\vecy\right) + \vecd_\vecy = (\matC_\vecy \cdot \widehat{\matA}_\vecy) \cdot J(x) + (\matC_\vecy \cdot \widehat{\vecb}_\vecy + \vecd_\vecy).
        \end{align*}
        Thus the simulation of $\widehat{P}$ by $\calB$ is implicitly setting $\matA_\vecy := \matC_\vecy \cdot \widehat{\matA}_\vecy$ and $\vecb_\vecy := \matC_\vecy \cdot \widehat{\vecb}_\vecy + \vecd_\vecy$.

        In the current hybrid, we explicitly compute $\matA_\vecy, \vecb_\vecy$ as above and use them to define the primal and inverse programs as follows:
        \begin{itemize}
            \item $P(x) = (\vecy, \matA_\vecy \cdot J(x) + \vecb_\vecy)$, where $\vecy = F(x)$,
            \item $P^{-1}(\vecy, \vecu) = \begin{cases} \Pi^{-1}(\kin, \vecw \| z) & \exists \, \vecw, \vecz: (\Pi(\kout, \vecy) = \vecw \| 0^{d-r}) \land (\matA_\vecy \cdot \vecz + \vecb_\vecy = \vecu), \\ \bot & \text{otherwise}. \end{cases}$
        \end{itemize}

        As we previously argued, $P$ and $\widehat{P}$ are functionally equivalent. Moreover, on any vector $\vecy \notin \Im(F)$, both $P^{-1}$ and $\widehat{P}^{-1}$ output $\bot$. On every other vector, both programs are the uniquely defined inverses of $P$ and $\widehat{P}$, respectively, by construction. Thus, the inverse programs are also functionally equivalent. It therefore follows from the security of the $\IO$ scheme that this change is $(f(\kappa), O(1/f(\kappa)))$-computationally indistinguishable.
        \item \textbf{$\mathsf{Hyb}_3$: Taking $\matA_\vecy$ and $\vecb_\vecy$ to be the direct outputs of the PRF $\sfF$.}
        In the previous hybrid, we computed $\matA_\vecy := \matC_\vecy \cdot \widehat{\matA}_{\vecy}$ and $\vecb_\vecy := \matC_\vecy \cdot \widehat{\vecb}_\vecy + \vecd_\vecy$, where $\widehat{\matA}_\vecy, \widehat{\vecb}_\vecy$ are defined by the outputs of the PRPs $\Pi^{-1}(\kin, \cdot)$ and $\Pi(\kout, \cdot)$ while $\matC_\vecy$ and $\vecd_\vecy$ are computed from the output of $\sfF(k_{\sfF}, \vecy)$.

        Our goal will be to apply Lemma \ref{lemma:obfuscating_samplers}, so we begin by describing two distributions and a puncturable PRF. We first fix our PRP keys $\kin$ and $\kout$, which subsequently fix $\widehat{\matA}_\vecy$ and $\widehat{\vecb}_\vecy$ for every vector $\vecy$.

        The first distribution $\calD_0$ takes as input $\vecy$ and randomness $r$, uses $r$ to generate $(\matC_\vecy, \vecd_\vecy)$, computes $\matA_\vecy := \matC_\vecy \cdot \widehat{\matA}_{\vecy}$ and $\vecb_\vecy := \matC_\vecy \cdot \widehat{\vecb}_\vecy + \vecd_\vecy$, and outputs $(\matA_\vecy, \vecb_\vecy)$. The second distribution $\calD_1$ takes as input $\vecy$ and randomness $r$ and uses $r$ to directly generate $(\matA_\vecy, \vecb_\vecy)$.
        
        $\calD_0$ and $\calD_1$ are statistically equivalent by the fact that $\matC_{\vecy}$ is a uniformly random full-rank matrix, $\widehat{\matA}_{\vecy}$ is a nonzero vector, and $\vecd_\vecy$ is a uniformly random vector. We now define the circuits $E_0(\vecy) = \calD_0(\vecy; \sfF(k_{\sfF}, \vecy))$ and $E_1(\vecy) = \calD_1(\vecy; \sfF(k'_{\sfF}, \vecy))$ for freshly sampled keys $k_{\sfF}, k'_{\sfF}$. Observing that the circuit $E_0$ is only used black-box in $P$ and $P^{-1}$, Lemma \ref{lemma:obfuscating_samplers} implies that switching to $E_1$ is $(f(\kappa)-\poly(\kappa), O(2^d/f(\kappa)))$-computationally indistinguishable. 
    \end{itemize}

    Finally, observe that the distribution of programs generated in $\mathsf{Hyb}_3$ is precisely the marginal distribution of $(\overline{\calP}, \overline{\calP}^{-1})$ in the output of $\widetilde{\Setup}(1^\secp, r+1, r, 0)$. Hence, by assumption, the probability that $\calB$ finds a collision in this hybrid is at least $\eps$. It follows that the probability that $\calB$ finds a collision in $\mathsf{Hyb}_0$ is at least 
        \[ \eps_{\calB} \geq \eps - O\left(\frac{1}{f(\kappa)}\right) - O\left(\frac{1}{f(\kappa)}\right) - O\left(\frac{2^d}{f(\kappa)}\right) = \eps - \negl(\secp). \]
\end{proof}

\begin{lemma}\label{lemma:reduce_to_collision}
    Suppose there is a $\QPT$ algorithm $\calA$ such that
        \[ \Pr[(\widehat{y}_0 = \widehat{y}_1) \land (\widehat{x}_0 \neq \widehat{x}_1):\begin{aligned} \calF &\gets \widehat{\Setup}(1^{\secp}) \\ (\widehat{x}_0, \widehat{x}_1) &\gets \calA(\calF) \\ \widehat{y}_b &\gets \calF(\widehat{x}_b)\end{aligned}] \geq \eps, \]
    for some non-negligible function $\eps := \eps(\secp)$.

    Let $N, M \in \bbN^{+}$ be such that $N \leq r+1-\secp^c$ for some constant $c > 0$, and $M < d-r+N$. For any circuit $Q: \{0, 1\}^N \to \{0, 1\}^M$, define
        \[ \rho(Q) := \Pr_{z\gets\{0,1\}^N}\left[\left|Q^{-1}(Q(z))\right|=2\right]. \]

    Suppose that the primitives used in Construction \ref{fig:oss-scheme} are $(f(\kappa), \frac{1}{f(\kappa)})$-secure for $f(\kappa) := 2^{\kappa^{\delta}}$ for some constant $\delta > 0$. Then for sufficiently large polynomials $\kappa$ and $p$ there is a $\QPT$ algorithm $\calB$ such that
        \[ \Pr\left[(Q(x_0) = Q(x_1)) \land (x_0 \neq x_1): (x_0, x_1) \gets \calB(Q)\right] \geq \frac{\rho(Q)}{2^{r+1-N}} \left(\eps-\negl(\secp)\right). \]
\end{lemma}
\begin{proof}
    Let $\tau := r + 1 - N$. Upon receiving the description of $Q$, $\calB$ samples two permutable PRP keys $k_{\mathsf{in}},k_{\mathsf{out}}\gets\{0,1\}^{\kappa}$, defining permutations over $\{0,1\}^{r+1}$ and $\{0,1\}^d$, respectively.

    Let $L_0: \{0, 1\}^{r+1} \to \{0, 1\}^d$ denote the function that discards its last input bit and pads the resulting string with zeros; i.e. $L_0(w \| b) = w \| 0^{d-r}$. We now define the function $L: \{0,1\}^{r+1} \to \{0,1\}^d$ as follows:
        \[ L(a \| z) := \begin{cases} 0^\tau \| Q(z) \| 0^{d-\tau-M} & \text{if $a = 0^\tau$}, \\ L_0(a \| z) & \text{otherwise}. \end{cases} \]
    $\calB$ generates the obfuscation $\calF' \gets \IO(1^\kappa, 1^{p}, F')$, where $F'(x):= \Pi^{-1}(\kout, L(\Pi(\kin, x)))$. $\calB$ runs $(x_0, x_1) \gets \calA(\calF')$, computes $a_b \| z_b \gets \Pi(\kin, x_b)$. $\calB$ outputs $(z_0, z_1)$ if $\calA$ finds a collision in $\calF'$ and $a_0 = a_1 = 0^\tau$, and outputs $(0^N, 0^N)$ otherwise. We denote the probability that $\calB$ finds a collision in $Q$ by $\eps_{\calB}$.

    Observe that $\calB$ is $\QPT$ assuming $\calA$ is $\QPT$, and $\calA$ finds a collision in $\calF'$ where $a_0 = a_1 = 0^\tau$ precisely whenever $\calB$ outputs a collision in $Q$. We first show that $\calA$ finds a collision in $\calF'$ with essentially the same probability as in the original experiment by considering the following two hybrids:
    \begin{itemize}
        \item \textbf{$\mathsf{Hyb}_0$: The original execution of $\calA$.} We denote the success probability of $\calA$ in this hybrid by $\eps_0$.
        \item \textbf{$\mathsf{Hyb}_1$: Removing the sparse trigger.}
        Instead of obfuscating $F'$, the reduction obfuscates the circuit $F(x) := \Pi^{-1}(\kout, L_0(\Pi(\kin, x)))$. Note that by assumption the success probability of $\calA$ in this hybrid is at least $\eps$.
    \end{itemize}
    We claim that the current and previous hybrids are computationally indistinguishable. Indeed, the circuits $L_0$ and $L$ both preserve the first $\tau$ bits of their inputs, and differ only on inputs whose first $\tau$ bits are all zero. Applying \cite[Lemma 45]{SZ25}, we conclude that $\mathsf{Hyb}_0$ and $\mathsf{Hyb}_1$ are $(f(\tau)/\poly(\kappa), O(1/f(\kappa) + 1/f(\tau) + 2^{-\tau}))$-computationally indistinguishable. Thus, we have that
        \[ \eps_0 \geq \eps - O\left(\frac{1}{f(\kappa)} + \frac{1}{f(\tau)} + 2^{-\tau}\right) = \eps - \negl(\secp). \]

    Recall that $F' = \Pi(\kout, \cdot)^{-1} \circ L \circ \Pi(\kin, \cdot)$. For every $u \in \{0, 1\}^d$, define
        \[ p_u := \Pr\left[(x_0 \neq x_1) \land (L(\Pi(\kin, x_0)) = L(\Pi(\kin, x_1)) = u) :
        \begin{array}{l}
        \kin, \kout \gets \{0, 1\}^{\kappa} \\
        \calF' \gets \IO(1^{\kappa}, 1^p, F') \\
        (x_0, x_1) \gets \calA(\calF')
        \end{array}\right]. \]

    By the analysis of the previous hybrids, $\sum_{u \in \{0, 1\}^d} p_u \geq \eps - \negl(\secp)$. We first show that for every two strings $u, v$ having exactly two preimages under $L$, $|p_u - p_v| \leq 2^{-2r}$, assuming $\kappa$ is a sufficiently large polynomial. 

    Let $u \neq v$ be distinct labels such that $L^{-1}(u) = \{w_0, w_1\}$ and $L^{-1}(v) = \{w'_0, w'_1\}$. Define the involution $\gamma := (w_0 \; w'_0)(w_1 \; w'_1)$ over $\{0, 1\}^{r+1}$ that exchanges these two preimage sets pointwise. Similarly, let $\theta :=(u \; v)$ denote the permutation over $\{0, 1\}^d$ which swaps $u$ and $v$; note that $L \circ \gamma = \theta \circ L$.

    We now consider the following hybrids:
    \begin{itemize}
        \item \textbf{$\mathsf{Hyb}_2$.} We run $\calA$ on $\calF'$. We say that $\calA$ succeeds if it outputs two distinct inputs whose corresponding label under $L$ is $v$. By definition, its success probability in this hybrid is $p_v$.
        \item \textbf{$\mathsf{Hyb}_3$.} We run $\calA$ on an obfuscation of the program $F'_3 := \Pi^{-1}(\kout, \cdot) \circ L \circ \gamma \circ \Pi(\kin, \cdot)$. We now say that $\calA$ succeeds if $x_0 \neq x_1$ and $L(\gamma(\Pi(\kin, x_0))) = L(\gamma(\Pi(\kin, x_1))) = v$.

        By the security of the permutable PRP, using the hybrid argument of \cite[Lemma 42]{SZ25}, the success probabilities of $\calA$ in the current and previous hybrids differ by at most $O(1/f(\kappa))$.
        \item \textbf{$\mathsf{Hyb}_4$.} We replace the output permutation $\Pi(\kout, \cdot)$ with $\theta \circ \Pi(\kout, \cdot)$. That is, we run $\calA$ on an obfuscation of the program
            \[ F'_4 := (\theta \circ \Pi(\kout, \cdot))^{-1} \circ L \circ \gamma \circ \Pi(\kin, \cdot) = \Pi^{-1}(\kout, \cdot) \circ \theta^{-1} \circ L \circ \gamma \circ \Pi(\kin, \cdot). \]
        The success condition remains identical to that in the previous hybrid. Once again, by the security of the permutable PRP, the success probabilities in the current and previous hybrids differ by at most $O(1/f(\kappa))$.
        \item \textbf{$\mathsf{Hyb}_5$.} We run $\calA$ on $\calF'$ while retaining the success condition of $\mathsf{Hyb}_4$. Observe that
            \[ F'_4 = \Pi(\kout, \cdot)^{-1} \circ \theta^{-1} \circ L \circ \gamma \circ \Pi(\kin, \cdot) = \Pi(\kout, \cdot)^{-1} \circ \theta^{-1} \circ \theta \circ L \circ \Pi(\kin, \cdot) = \Pi(\kout, \cdot)^{-1} \circ L \circ \Pi(\kin, \cdot). \]
        Thus, $F'_4$ is functionally equivalent to $F'$, so by the security of $\IO$, the success probabilities in the current and previous hybrids differ by at most $O(1/f(\kappa))$. 

        However, since $L \circ \gamma = \theta \circ L$, this success condition is equivalent to $x_0 \neq x_1$ and $L(\Pi(\kin, x_0)) = L(\Pi(\kin, x_1)) = u$. Consequently, the success probability of $\calA$ in this hybrid is precisely $p_u$.
    \end{itemize} 
    We conclude that $|p_u-p_v| \leq O\left(\frac{1}{f(\kappa)}\right) \leq 2^{-2r}$ for sufficiently large $\kappa$.   

    Let $\calU$ denote the set of outputs of $L$ whose first $\tau$ bits are not all zero, and let $\calV$ denote the set of outputs whose first $\tau$ bits are all zero and that have exactly two preimages under $L$. By definition, we have that $|\calU| = (2^\tau-1)2^{N-1}$ while $|\calV| = \rho(Q) \cdot 2^{N-1}$.

    Recall that $\calB$ succeeds if and only if $\calA$ finds a collision in $\calF'$ where $a_0 = a_1 = 0^{\tau}$. Thus, $\eps_{\calB} = \sum_{u: u_{[1:\tau]} = 0^\tau} p_u$. Thus, we have that $\sum_{u \in \calU} p_u \geq \eps - \negl(\secp) - \eps_{\calB}$. From the previous argument, for every $u \in \calU$ and $v \in \calV$, $p_v \geq p_u-2^{-2r}$. Thus we obtain
    \begin{align*}
        \eps_{\calB} & \geq \sum_{v \in \calV} p_v \geq |\calV| \left(\frac{1}{|\calU|}\sum_{u \in \calU} p_u - 2^{-2r}\right) \\
        &\geq \frac{|\calV|}{|\calU|} \left(\eps - \negl(\secp) - \eps_{\calB} - |\calU| \cdot 2^{-2r}\right).
    \end{align*}
    
    Rearranging the above inequality, we conclude that
    \begin{align*}
        \eps_{\calB} &\geq \frac{|\calV|}{|\calU|+|\calV|}\left(\eps - \negl(\secp) - |\calU| \cdot 2^{-2r}\right) \\
        &\geq \frac{\rho(Q)}{2^\tau-1+\rho(Q)} \left(\eps - \negl(\secp) - 2^{-r}\right) \\
        &\geq \frac{\rho(Q)}{2^\tau} \left(\eps-\negl(\secp)\right) \\
        &= \frac{\rho(Q)}{2^{r+1-N}} \left(\eps - \negl(\secp)\right),
    \end{align*}
    as desired.
\end{proof}

By combining Lemmas \ref{lemma:bloating_dual}, \ref{lemma:simulating_dual}, \ref{lemma:simulating_inverse}, and \ref{lemma:reduce_to_collision}, we see that our hash function is collision-resistant. 

\begin{corollary}\label{corollary:hash_cr}
    Let $\secp \in \bbN$ and set all other parameters accordingly to Construction \ref{fig:oss-scheme}. Suppose that the primitives used in Construction \ref{fig:oss-scheme} are $(f(\kappa), \frac{1}{f(\kappa)})$-secure for $f(\kappa) := 2^{\kappa^{\delta}}$ for some constant $\delta > 0$, and that there exist $(f(\kappa), \frac{1}{f(\kappa)})$-secure collision-resistant hash functions.
    
    Then, for every $\QPT$ algorithm $\calA$, 
        \[ \Pr_{\substack{\CRS \gets \Setup(1^{\secp}) \\ (x_0, x_1) \gets \calA(\CRS)}}\left[(x_0 \neq x_1) \land (\Hash(\CRS, x_0) = \Hash(\CRS, x_1))\right] \leq \negl(\secp). \]
\end{corollary}
\begin{proof}
    Suppose for the sake of contradiction that there exists a $\QPT$ algorithm $\calA$ such that
        \[ \Pr_{\substack{\CRS \gets \Setup(1^{\secp}) \\ (x_0, x_1) \gets \calA(\CRS)}}\left[(x_0 \neq x_1) \land (\Hash(\CRS, x_0) = \Hash(\CRS, x_1))\right] \geq \eps(\secp), \]
    for some non-negligible function $\eps = \eps(\secp)$.

    By Lemmas $\ref{lemma:bloating_dual}$, $\ref{lemma:simulating_dual}$, and $\ref{lemma:simulating_inverse}$, there exists a $\QPT$ algorithm $\calB$ such that
        \[ \Pr\left[(\widehat{y_0} = \widehat{y_1}) \land (\widehat{x_0} \neq \widehat{x_1}): \begin{aligned} \calF &\gets \widehat{\Setup}(1^\secp) \\ (\widehat{x_0}, \widehat{x_1}) &\gets \calB(\calF) \\ \widehat{y_b} &\gets \calF(\widehat{x_b}) \end{aligned} \right] \geq \eps/2 - \negl(\secp). \]

    Let $\calH$ be a family of $(f(\kappa), \frac{1}{f(\kappa)})$-secure CRHFs. By polynomially rescaling the security parameter, we may assume without loss of generality that $\calH$ is $(2^{2t},2^{-2t})$-secure at security parameter $t$, and that each $h \gets \calH(1^t)$ has input length $q(t)$ and output length $m(t)$, where $m(t) < q(t) = \poly(t)$. Set $t := \lceil \secp^{1/C} \rceil$ and $N := r+1-t$, for a sufficiently large constant $C$ such that $q(t) \leq N$. Given $h \gets \calH(1^t)$, we can define a compressing function $\overline{h}: \{0, 1\}^N \to \{0, 1\}^M$, where $M := N-q(t)+m(t)$, by setting $\overline{h}(w\|z) := w \| h(z)$, so that every collision in $\overline{h}$ also yields a collision in $h$.
    
    For every $j \in \{0, \ldots, N-1\}$, define the function $Q_j(z) := \overline{h}(z) \| z_{[1:j]}$. Since $M < N$ and $d = 2r$, we have $M+j \leq 2N-2 \leq d-t$, so each $Q_j$ satisfies the conditions of Lemma $\ref{lemma:reduce_to_collision}$. Moreover, every collision in $Q_j$ yields a collision in $\overline{h}$ and hence in $h$.
    \begin{claim}
        $\bbE_{j \gets \{0, \ldots, N-1\}}[\rho(Q_j)] \geq \frac{1}{N^2}$.
    \end{claim}
    \begin{proof}
        For every $j \in \{0, \ldots, N-1\}$, let $\calS_j$ denote the partition of $\{0, 1\}^N$ into the preimage sets of $Q_j$. Observe that $\calS_{j+1}$ is obtained from $\calS_j$ by partitioning each preimage set according to the $(j+1)$-st bit of its elements.

        Since $\overline{h}$ is compressing, we have that $|\calS_0| \leq 2^{N-1}$. On the other hand, since $Q_N$ is injective, we have that $|\calS_N| = 2^N$. Thus, by an averaging argument it follows that there exists $j \in \{0, \ldots, N-1\}$ such that $|\calS_{j+1}|-|\calS_j| \geq 2^{N-1}/N$. Since no set in $\calS_j$ can split into more than two sets in $\calS_{j+1}$, this means at least $2^{N-1}/N$ sets in $\calS_j$ split into two nonempty sets. For any such set $S \in \calS_j$, if we look at how it gets increasingly partitioned towards $\calS_N$, we know that it splits entirely into singleton sets in $\calS_N$, which implies there must be some set of size two which gets split at some stage $j \leq k \leq N-1$. Such a preimage set of size two contributes precisely $2^{1-N}$ to $\rho(Q_k)$. Consequently, $\sum_{j=0}^{N-1} \rho(Q_j) \geq 2^{1-N} \cdot 2^{N-1}/N = \frac{1}{N}$.

        Dividing by $N$, we conclude that $\bbE_j[\rho(Q_j)] \geq \frac{1}{N^2}$, as desired.
    \end{proof}
    We now consider the $\QPT$ algorithm $\calC$ that, upon receiving the description of $h$, samples $j \gets \{0, \ldots, N-1\}$, constructs the circuit $Q_j$, and invokes the reduction of Lemma $\ref{lemma:reduce_to_collision}$ on $Q_j$ and $\calB$.
    
    By Lemma $\ref{lemma:reduce_to_collision}$ and the preceding claim, the probability that $\calC$ finds a collision in $h$ is at least
    \begin{align*}
        \bbE_{j \gets \{0, \ldots, N-1\}}\left[\frac{\rho(Q_j)}{2^{r+1-N}}(\eps/2-\negl(\secp))\right] &\geq \frac{2^{-t}}{N^2}(\eps/2-\negl(\secp)) > 2^{-2t},
    \end{align*}
    for infinitely many values of $t$. But this contradicts the assumed $(2^{2t}, 2^{-2t})$-security of $\calH$, thereby completing the proof.
\end{proof}

\begin{corollary}\label{corollary:strong_security}
    Let $\secp \in \bbN$ and set all other parameters accordingly to Construction \ref{fig:oss-scheme}. Then, for every $\QPT$ algorithm $\calA$,
    \[ \Pr_{\substack{\CRS \gets \Setup(1^{\secp}) \\ (\pk, m_0, \sigma_0, m_1, \sigma_1) \gets \calA(\CRS)}}\left[\begin{array}{l} (m_0, \sigma_0) \neq (m_1, \sigma_1) \hspace{5pt} \land \\ \forall b \in \{0, 1\}, \Ver(\CRS, \pk, m_b, \sigma_b) = 1 \end{array}\right] \leq \negl(\secp). \]
\end{corollary}

\bibliographystyle{alpha}
\bibliography{references.bib}

@inproceedings{AGKZ20,
  title={One-shot signatures and applications to hybrid quantum/classical authentication},
  author={Amos, Ryan and Georgiou, Marios and Kiayias, Aggelos and Zhandry, Mark},
  booktitle={Proceedings of the 52nd Annual ACM SIGACT Symposium on Theory of Computing},
  pages={255--268},
  year={2020}
}

@misc{Ant26,
  author       = {{Anthropic}},
  title        = {Obfuscation from {LPN} Alone},
  year         = {2026},
  month        = dec,
  howpublished = {Cryptography Research Notes, Note 000022},
  url          = {https://github.com/anthropics/crypto-notes/blob/main/notes/000022-io-from-lpn/io-from-lpn.pdf}
}

@misc{BCNY26,
      author = {Kaniuar Bacho and Alexandru Cojocaru and Ryo Nishimaki and Takashi Yamakawa},
      title = {On the Power of Indistinguishability Obfuscation, One-Way Functions, and Worst-Case Hardness},
      howpublished = {Cryptology {ePrint} Archive, Paper 2026/3599},
      year = {2026},
      url = {https://eprint.iacr.org/2026/3599}
}

@inproceedings{BLVW19,
  title={Worst-case hardness for LPN and cryptographic hashing via code smoothing},
  author={Brakerski, Zvika and Lyubashevsky, Vadim and Vaikuntanathan, Vinod and Wichs, Daniel},
  booktitle={Annual international conference on the theory and applications of cryptographic techniques},
  pages={619--635},
  year={2019},
  organization={Springer}
}

@inproceedings{BPW15,
  title={Perfect structure on the edge of chaos: Trapdoor permutations from indistinguishability obfuscation},
  author={Bitansky, Nir and Paneth, Omer and Wichs, Daniel},
  booktitle={Theory of Cryptography Conference},
  pages={474--502},
  year={2015},
  organization={Springer}
}

@misc{CCM26,
  title={Functional Encryption for all Circuits and More from Learning with Errors},
  author = {Champion, Jeffrey and Cini, Valerio and Malavolta, Giulio},
  key={hexagon:2612.06763v1},
  howpublished={Hexagon preprint hexagon:2612.06763v1},
  year={2026},
  note={Contributor credit: Jeffrey Champion; Valerio Cini; Giulio Malavolta. Text origin: Primarily AI-generated. None of this contribution has been checked and understood by any human},
  url={https://hexagonmath.org/2612.06763v1}
}

@inproceedings{CLTV15,
  author       = {Ran Canetti and
                  Huijia Lin and
                  Stefano Tessaro and
                  Vinod Vaikuntanathan},
  editor       = {Yevgeniy Dodis and
                  Jesper Buus Nielsen},
  title        = {Obfuscation of Probabilistic Circuits and Applications},
  booktitle    = {Theory of Cryptography - 12th Theory of Cryptography Conference, {TCC}
                  2015, Warsaw, Poland, March 23-25, 2015, Proceedings, Part {II}},
  series       = {Lecture Notes in Computer Science},
  volume       = {9015},
  pages        = {468--497},
  publisher    = {Springer},
  year         = {2015},
  url          = {https://doi.org/10.1007/978-3-662-46497-7\_19},
  doi          = {10.1007/978-3-662-46497-7\_19},
  bibsource    = {dblp computer science bibliography, https://dblp.org}
}

@article{DS22,
  title={On the necessity of collapsing.},
  author={Dall'Agnol, Marcel and Spooner, Nicholas},
  journal={IACR Cryptol. ePrint Arch.},
  volume={2022},
  pages={786},
  year={2022}
}

@article{GMR88,
  author       = {Shafi Goldwasser and
                  Silvio Micali and
                  Ronald L. Rivest},
  title        = {A Digital Signature Scheme Secure Against Adaptive Chosen-Message
                  Attacks},
  journal      = {{SIAM} J. Comput.},
  volume       = {17},
  number       = {2},
  pages        = {281--308},
  year         = {1988},
  url          = {https://doi.org/10.1137/0217017},
  doi          = {10.1137/0217017},
  bibsource    = {dblp computer science bibliography, https://dblp.org}
}

@inproceedings{HSVZ26,
  title={Uncloneable cryptography in linear quantum memory},
  author={Huang, Andrew and Shmueli, Omri and Vaikuntanathan, Vinod and Zhandry, Mark},
  booktitle={Annual International Cryptology Conference},
  pages={247--278},
  year={2026},
  organization={Springer}
}

@article{SZ25,
  title={On One-Shot Signatures, Quantum vs Classical Binding, and Obfuscating Permutations},
  author={Shmueli, Omri and Zhandry, Mark},
  journal={Cryptology ePrint Archive},
  year={2025}
}

@inproceedings{YZW+19,
  title={Collision resistant hashing from sub-exponential learning parity with noise},
  author={Yu, Yu and Zhang, Jiang and Weng, Jian and Guo, Chun and Li, Xiangxue},
  booktitle={International Conference on the Theory and Application of Cryptology and Information Security},
  pages={3--24},
  year={2019},
  organization={Springer}
}

@article{Zha21b,
  title={Quantum lightning never strikes the same state twice. or: quantum money from cryptographic assumptions},
  author={Zhandry, Mark},
  journal={Journal of Cryptology},
  volume={34},
  number={1},
  pages={6},
  year={2021},
  publisher={Springer}
}
\end{document}